\documentclass[11pt]{article}

\usepackage[T1]{fontenc}
\usepackage[utf8]{inputenc}
\usepackage{lmodern}
\usepackage[a4paper,margin=1in]{geometry}
\usepackage{amsmath,amssymb,amsthm,mathtools}
\usepackage{booktabs}
\usepackage{graphicx}
\usepackage[round,authoryear]{natbib}
\usepackage{microtype}
\usepackage{xcolor}
\usepackage{authblk}
\usepackage{enumitem}
\setlist[itemize]{leftmargin=2.4em,labelsep=0.6em,itemsep=2pt,topsep=3pt}
\usepackage[colorlinks=true,linkcolor=blue!50!black,citecolor=blue!50!black,urlcolor=blue!50!black]{hyperref}
\hypersetup{
  pdftitle={Detecting distinct tail shapes from grouped maxima},
  pdfauthor={Felipe Ricardo Santos de Gusm\~ao, P\^amella Bezerra Cavalcanti Teixeira and \^Anttony Teixeira de Oliveira},
  pdfkeywords={detection boundary, extreme values, Gauss quadrature, grouped data, Hankel matrix, inverse Weibull distribution, order testing, Prony method}
}

\newtheorem{theorem}{Theorem}
\newtheorem{proposition}{Proposition}
\newtheorem{lemma}{Lemma}
\theoremstyle{remark}
\newtheorem{remark}{Remark}

\newcommand{\R}{\mathbb{R}}
\newcommand{\pr}{\operatorname{pr}}
\newcommand{\TV}{\mathrm{TV}}
\newcommand{\diag}{\operatorname{diag}}
\newcommand{\hp}{\hat p}
\DeclareMathOperator{\rank}{rank}
\numberwithin{equation}{section}

\title{Detecting distinct tail shapes from grouped maxima}
\author[1]{\mbox{Felipe Ricardo Santos de Gusm\~ao}}
\author[2]{\mbox{P\^amella Bezerra Cavalcanti Teixeira}}
\author[1]{\mbox{\^Anttony Teixeira de Oliveira}}
\affil[1]{Instituto de Matem\'atica, Estat\'istica e F\'isica (IMEF),\protect\\ Universidade Federal do Rio Grande (FURG), Rio Grande, RS, Brazil}
\affil[2]{Centro de Ci\^encias Computacionais (C3),\protect\\ Universidade Federal do Rio Grande (FURG), Rio Grande, RS, Brazil}

\date{}

\begin{document}
\maketitle

\begin{abstract}
The maximum of independent inverse Weibull variables has a distribution function whose negative logarithm is a positive combination of inverse powers, so the law determines the distinct shape parameters and the total coefficient attached to each. We study how much of this information survives when each maximum is recorded only through the bin it falls in, for a fixed set of cutpoints. On a geometric grid the negative logarithms of the cumulative probabilities at the cutpoints are power moments of a finite positive measure, which places the problem within the classical Prony and Hankel moment framework. We show that $2r$ cutpoints identify every law with at most $r$ distinct shapes; that, among such laws, $2r-1$ cutpoints determine whether there are exactly $r$; and that, for $r\ge2$, $2r-2$ cutpoints do not. For a cluster of $m$ shapes merging at scale $h$, we establish a sharp detection boundary against laws with at most $m-1$ shapes: detection is impossible when $nh^{4m-4}\to0$, and a test whose size is at most $\alpha$ for every sample size has power tending to one when $nh^{4m-4}\to\infty$. The lower bound rests on a positive Gauss quadrature with one fewer node and holds for every fixed finite set of cutpoints, so no other fixed grid improves the rate exponent. For two shapes, three cutpoints support a simpler studentized test with an asymptotic critical value, whose local power on the $n^{-1/4}$ scale is derived in closed form and agrees closely with simulation.
\end{abstract}

\noindent\textit{Some key words}: Detection boundary; Extreme value; Gauss quadrature; Grouped data; Hankel matrix; Inverse Weibull distribution; Order testing; Prony's method.


\section{Introduction}\label{sec:intro}

A parallel system fails when its last component fails, a network is saturated when its most loaded link is, and many environmental records report the largest of several concurrent measurements. We model each recorded quantity as the maximum of independent positive component variables. When the components follow inverse Weibull, or Fr\'echet, distributions $\exp(-\lambda x^{-\sigma})$ on $x>0$, the maximum has distribution function
\begin{equation}\label{eq:model}
F(x)=\exp\Bigl\{-\sum_{j=1}^{k}a_j x^{-s_j}\Bigr\}\quad(x>0),
\end{equation}
where $s_1<\dots<s_k$ are the distinct shapes present and $a_j>0$ is the total coefficient carried by shape $s_j$. The survival function $1-F$ is regularly varying with index $-s_1$, so the smallest shape fixes the extreme-value index $\xi=1/s_1$ of the maximum; the remaining shapes enter the tail only through subdominant terms. An apparently single tail shape may therefore conceal several neighbouring shapes whose presence is most visible at moderate levels.

We study this question when the maxima are not recorded exactly. Instruments, inspection schedules and published summaries often report only the class into which an observation falls, for a fixed set of cutpoints. The questions are then which distinctions such grouped data can ever resolve, and, for those that can be resolved, how large a sample is needed when the shapes are close. We answer both for geometric grids of cutpoints, on which the negative logarithms of the cumulative probabilities at the cutpoints become power moments of a finite positive measure. This brings the problem within the scope of Prony's method \citep{prony1795} and of Hankel moment matrices.

Our results are as follows. With exact cell probabilities, $2r$ cutpoints identify every law with at most $r$ shapes; among such laws, $2r-1$ cutpoints determine whether there are exactly $r$, although they do not identify the law; and, for $r\ge2$, $2r-2$ cutpoints cannot separate order $r$ from order $r-1$ (Proposition~\ref{prop:ident}). With $n$ grouped observations and a cluster of $m$ shapes whose spacing $h$ tends to zero, laws with $m$ shapes become indistinguishable from laws with at most $m-1$ shapes when $nh^{4m-4}\to0$. Conversely, a test whose size is at most $\alpha$ for every sample size detects them when $nh^{4m-4}\to\infty$ (Theorem~\ref{thm:boundary}). The lower bound holds for every fixed finite set of cutpoints, geometric or not (Proposition~\ref{prop:anygrid}), so no other fixed grid improves the exponent attained by the geometric one. For two shapes we give an explicit studentized test based on three cutpoints, with an asymptotic critical value, and compute its limiting power at the boundary scale $h\asymp n^{-1/4}$ (Proposition~\ref{prop:student}).

The mathematical tools are classical, but the statistical setting differs from the settings in which they have been used. Hankel moment matrices have long been used to determine the order of a mixing distribution \citep{lindsay1989,dacunha1997}, and local rates for estimating mixing distributions are known to deteriorate with overfitted order \citep{chen1995,heinrich2018}. \citet{wu2020} combine moment comparison with Gauss quadrature to obtain minimax rates for Gaussian mixtures. In signal processing, the stability of Prony systems with near-colliding nodes has been analysed by \citet{akinshin2021}, and super-resolution limits for Fourier measurements by \citet{batenkov2021}. Closest to our rate, \citet{liu2022} show that for $m$ positive point sources observed through noisy Fourier data, the separation at which the number of sources can be determined scales as the noise amplitude raised to the power $1/(2m-2)$; with noise of order $n^{-1/2}$ this is the exponent $1/(4m-4)$ in $n$ found below. In the present problem the moments are not moments of a mixing distribution or Fourier coefficients: they arise as negative logarithms of cumulative probabilities of a product of distribution functions, the noise is multinomial at nested thresholds, and the inferential target is the number of distinct shapes rather than the location of every node. Our contribution is to establish the boundary for this grouped experiment, with a test whose size is controlled for every sample size and, for two shapes, an explicit local power function. The product construction behind \eqref{eq:model} is developed in \citet[Sections~4.5--4.6]{gusmao2026}. To keep the paper self-contained, we prove the identification result we use (Lemma~\ref{lem:ident}).

\section{Model and observation scheme}\label{sec:model}

\subsection{The product model}

Let $X_1,\dots,X_J$ be independent with $\pr(X_i\le x)=\exp(-\lambda_i x^{-\sigma_i})$, $\lambda_i,\sigma_i>0$, and let $Y=\max_i X_i$. Then $\pr(Y\le x)=\prod_i\exp(-\lambda_i x^{-\sigma_i})$, which, after pooling components with equal shapes, has the form \eqref{eq:model} with distinct $s_j$ and $a_j>0$. Raising a component distribution function to a positive power multiplies its coefficient and leaves the form unchanged. We encode the law by its shape measure $\mu=\sum_{j=1}^k a_j\delta_{s_j}$, a finite positive atomic measure on $(0,\infty)$, and call the number $k$ of its atoms the order. The total mass $\sum_j a_j$ need not equal one.

\begin{lemma}\label{lem:ident}
The distribution function $F$ in \eqref{eq:model} determines the shape measure $\mu$.
\end{lemma}

\begin{proof}
Write $M(x)=-\log F(x)=\sum_{j=1}^k a_j x^{-s_j}$. As $x\to\infty$, $M(x)=a_1x^{-s_1}\{1+o(1)\}$, so $s_1=-\lim_{x\to\infty}\log M(x)/\log x$ and $a_1=\lim_{x\to\infty}x^{s_1}M(x)$. Replacing $M$ by $M-a_1x^{-s_1}$ and repeating recovers $(s_2,a_2),\dots,(s_k,a_k)$; the procedure stops after $k$ steps, when the remainder vanishes identically.
\end{proof}

Because $F$ depends on the components only through $\mu$, a division of the coefficient at one shape among several components cannot be detected, even when the components are labelled, as long as only their maximum is observed. The question of interest is therefore whether $\mu$ has one atom or several.

\subsection{Grouped observation on a geometric grid}

Fix $x_0>0$ and $d>0$, and consider the cutpoints $x_l=x_0e^{ld}$, $l=0,1,\dots$. We observe $n$ independent copies of $Y$, each recorded only through the bin of the partition determined by $x_0<x_1<\dots<x_{L-1}$ into which it falls. Equivalently, we observe the nested indicators $1(Y_i\le x_l)$. Neither the exact maxima nor the component variables are available.

Put $z_j=e^{-ds_j}\in(0,1)$ and $b_j=a_jx_0^{-s_j}>0$. Then
\begin{equation}\label{eq:moments}
M_l=-\log F(x_l)=\sum_{j=1}^k b_jz_j^l=\int z^l\,\nu(dz),\qquad \nu=\sum_{j=1}^k b_j\delta_{z_j},
\end{equation}
so the negative logarithms of the cumulative probabilities at the cutpoints are the power moments of $\nu$, a finite positive atomic measure on $(0,1)$. For fixed $(x_0,d)$, the map $\mu\mapsto\nu$ is a bijection between such measures on $(0,\infty)$ and on $(0,1)$, with inverse $s_j=-d^{-1}\log z_j$, $a_j=b_jx_0^{s_j}$; in particular $M_0=\nu(0,1)$. For $r\ge1$ let $H_r=(M_{i+j})_{0\le i,j<r}$ denote the $r\times r$ Hankel matrix, which involves $M_0,\dots,M_{2r-2}$, that is, the first $2r-1$ cutpoints.

\section{Identification from finitely many cutpoints}\label{sec:ident}

The following lemma is the classical Gauss quadrature property \citep[Ch.~3]{szego1975}, \citep[\S1.4]{gautschi2004}, stated in the form used repeatedly below.

\begin{lemma}\label{lem:quad}
Let $m\ge2$ and $\rho=\sum_{j=1}^m b_j\delta_{u_j}$ with $b_j>0$ and distinct real $u_j$. There is a positive measure $\tilde\rho$ with exactly $m-1$ atoms, all in the open interval $(\min_ju_j,\max_ju_j)$, such that $\int p\,d\tilde\rho=\int p\,d\rho$ for every polynomial $p$ of degree at most $2m-3$, and
\begin{equation}\label{eq:gap}
\int t^{2m-2}\,(\rho-\tilde\rho)(dt)=\int Q^2\,d\rho>0,
\end{equation}
where $Q$ is the monic polynomial of degree $m-1$ whose zeros are the atoms of $\tilde\rho$.
\end{lemma}

\begin{proof}
The Gram matrix $(\int t^{i+j}\,d\rho)_{0\le i,j<m-1}$ is positive definite because $\rho$ has $m>m-1$ atoms, so there is a unique monic $Q$ of degree $m-1$ with $\int Qt^i\,d\rho=0$ for $i\le m-2$. Let $y_1<\dots<y_q$ be the points of $(\min u_j,\max u_j)$ at which $Q$ changes sign. If $q<m-1$, then $Q(t)\prod_i(t-y_i)$ is a polynomial of constant sign on $[\min u_j,\max u_j]$ whose integral against $\rho$ vanishes by orthogonality. This is impossible, since this polynomial vanishes on the support of $\rho$ only where $Q$ does, and $Q$, of degree $m-1$, cannot vanish at all $m$ atoms. Hence $Q$ has $m-1$ simple zeros $v_1<\dots<v_{m-1}$ in the open interval. Let $\ell_k$ be the Lagrange polynomials for these nodes and put $\tilde\rho=\sum_kw_k\delta_{v_k}$ with $w_k=\int\ell_k\,d\rho$. If $\deg p\le2m-3$, write $p=qQ+r$ with $\deg q,\deg r\le m-2$. Then $\int qQ\,d\rho=0=\int qQ\,d\tilde\rho$, and $r$ is integrated exactly because it is interpolated exactly. Since $\deg\ell_k^2=2m-4$, we get $w_k=\int\ell_k^2\,d\tilde\rho=\int\ell_k^2\,d\rho>0$. Finally $t^{2m-2}-Q(t)^2$ has degree at most $2m-3$, and $Q^2$ vanishes on the atoms of $\tilde\rho$, which gives \eqref{eq:gap}. The integral $\int Q^2d\rho$ is positive because $Q$ does not vanish at every atom of $\rho$.
\end{proof}

\begin{proposition}\label{prop:ident}
Suppose that $F(x_0),\dots,F(x_{L-1})$ are known exactly and let $r\ge1$.
\begin{itemize}
\item[(i)] If $L\ge2r$, these values determine every shape measure of order at most $r$.
\item[(ii)] If $L\ge2r-1$, they determine, among shape measures of order at most $r$, whether the order equals $r$.
\item[(iii)] If $r\ge2$ and $L=2r-2$, then for every shape measure of order $r$ there is one of order $r-1$ with the same values $F(x_0),\dots,F(x_{L-1})$.
\item[(iv)] If $L=2r-1$, there are two distinct shape measures of order $r$ with the same values $F(x_0),\dots,F(x_{L-1})$.
\end{itemize}
\end{proposition}

\begin{proof}
Let $\nu=\sum_{j=1}^kb_j\delta_{z_j}$ with $k\le r$, and let $V_r=(z_j^i)$ be the $r\times k$ Vandermonde matrix. By \eqref{eq:moments}, $H_r=V_r\diag(b)V_r^{\top}$; equivalently, $c^\top H_rc=\sum_jb_jP_c(z_j)^2$ with $P_c(t)=\sum_ic_it^i$. Since the $z_j$ are distinct, $\rank V_r=k$, so $\rank H_r=k$. Thus, under the bound $k\le r$, $M_0,\dots,M_{2r-2}$ determine the order, and $\det H_r>0$ exactly when $k=r$, which proves~(ii). Without that bound, $\det H_r>0$ shows only that $k\ge r$. Given $k$, the polynomial $P(t)=\prod_j(t-z_j)=t^k+\sum_{i<k}c_it^i$ satisfies $\sum_{i'=0}^kc_{i'}M_{i+i'}=\int z^iP(z)\,\nu(dz)=0$ for $0\le i<k$, with $c_k=1$. This is a linear system for $(c_0,\dots,c_{k-1})$ with the positive definite matrix $H_k$, and it uses only $M_0,\dots,M_{2k-1}$, where $2k-1\le2r-1$. The nodes are the zeros of $P$, and the masses solve the invertible Vandermonde system $\sum_jb_jz_j^i=M_i$, $i<k$. This proves~(i). For~(iii), apply Lemma~\ref{lem:quad} to $\nu$ itself with $m=r$. The resulting measure has $r-1$ atoms inside $(\min z_j,\max z_j)\subset(0,1)$, positive weights, and the same $M_0,\dots,M_{2r-3}$. For~(iv), take $2r$ points $0<t_1<\dots<t_{2r}<1$ and put $c_i=1/\prod_{j\ne i}(t_i-t_j)$. The leading coefficient of the Lagrange interpolant of $t^l$ at these points is $\sum_ic_it_i^l$, which vanishes for $0\le l\le2r-2$. The sign of $c_i$ is $(-1)^{2r-i}$, so $\nu_+=\sum_{c_i>0}c_i\delta_{t_i}$ and $\nu_-=\sum_{c_i<0}|c_i|\delta_{t_i}$ are positive measures of order $r$ with disjoint supports and the same moments $M_0,\dots,M_{2r-2}$.
\end{proof}

For example, with two cutpoints every law is matched by the single shape with $b=M_0$ and $z=M_1/M_0$. Under a genuine two-shape law this $z$ lies strictly between the two nodes, so no sample size can reveal the second shape from $x_0$ and $x_1$ alone. Three cutpoints detect it but, by part~(iv), do not identify the two shapes and their coefficients; four identify both. The gap of one cutpoint between deciding the order and identifying the measure reappears in the rates below.

\section{A detection boundary for a merging cluster}\label{sec:boundary}

\subsection{Setting and main result}

Fix $m\ge2$ and use the $2m-1$ cutpoints $x_0,\dots,x_{2m-2}$, the minimum required by Proposition~\ref{prop:ident}(ii). Consider the alternatives
\begin{equation}\label{eq:cluster}
\nu_h=\sum_{j=1}^m b_j\,\delta_{z_*+hu_j}\qquad(h\downarrow0),
\end{equation}
where $0<z_*<1$, the offsets $u_1,\dots,u_m$ are fixed and distinct, and the masses $b_j$ are fixed and strictly positive. For small $h$ all nodes lie in $(0,1)$. The null hypothesis $H_0$ consists of all shape measures of order at most $m-1$. Write $p_l(\nu)=\exp\{-M_l(\nu)\}=F(x_l)$, let $P_\nu$ be the law of one grouped observation and $P_\nu^n$ that of $n$ independent observations, and let $\hp_l=n^{-1}\sum_{i=1}^n1(Y_i\le x_l)$. For $\alpha\in(0,1)$ define
\begin{equation}\label{eq:boxtest}
\varepsilon_n=\Bigl\{\frac{\log\{2(2m-1)/\alpha\}}{2n}\Bigr\}^{1/2},\qquad
\phi_n=1\Bigl\{\text{no }\nu'\in H_0\text{ satisfies }\max_{0\le l\le2m-2}|p_l(\nu')-\hp_l|\le\varepsilon_n\Bigr\}.
\end{equation}
Thus $\phi_n$ rejects when the simultaneous confidence box for the cutpoint probabilities contains no law with fewer than $m$ shapes.

\begin{theorem}\label{thm:boundary}
Let $h=h_n\to0$ and let $\nu_h$ be as in \eqref{eq:cluster}.
\begin{itemize}
\item[(i)] If $nh^{4m-4}\to0$, there are $\tilde\nu_h\in H_0$ with $\|P^n_{\nu_h}-P^n_{\tilde\nu_h}\|_{\TV}\to0$. Consequently every sequence of tests with size at most $\alpha$ over $H_0$ has power at most $\alpha+o(1)$ against $\nu_h$.
\item[(ii)] For every $n$, the test \eqref{eq:boxtest} satisfies $\sup_{\nu\in H_0}E_\nu\phi_n\le\alpha$. If $nh^{4m-4}\to\infty$, then $E_{\nu_h}\phi_n\to1$.
\end{itemize}
The test \eqref{eq:boxtest} uses neither the masses, nor the offsets, nor the cluster centre.
\end{theorem}

The proof is given in Appendix~\ref{app:boundary}. In terms of spacing, the boundary is $h\asymp n^{-1/(4m-4)}$: $n^{-1/4}$ for two shapes and $n^{-1/8}$ for three. The lower bound is driven by the null laws $\tilde\nu_h$, obtained by pushing the quadrature measure of Lemma~\ref{lem:quad} forward under $u\mapsto z_*+hu$. They match $M_0,\dots,M_{2m-3}$ exactly and differ from $\nu_h$ in $M_{2m-2}$ by $h^{2m-2}\int Q^2\,d\rho$. The upper bound rests on the fact that the smallest eigenvalue of $H_m(\nu_h)$ is of exact order $h^{2m-2}$, whereas it vanishes for every null law.

\begin{remark}\label{rem:geometry}
The proof uses fixed $b_j$ and $u_j$ only through bounds that remain valid if $b_j=b_j(h)\to b_j>0$ and $u_j=u_j(h)\to u_j$, with the limits distinct. In particular, Theorem~\ref{thm:boundary} applies to clusters $s_j=s_*+hu'_j$ that are affine in the shape coordinates, since then $z_j=z_*+hu_j(h)$ with $u_j(h)\to-dz_*u'_j$. The theorem excludes masses that vanish and offsets that themselves merge. It is local: its constants depend on the cluster geometry, and it gives neither a universal critical power for $m\ge3$ nor an optimal minimax constant. For a specified null law, the detection rate depends on the first nonzero discrepancy in the cutpoint probabilities, and it may improve when lower-order moment differences persist. Take the null $\nu_0=B\delta_{z_*}$ with $B=\sum_jb_j$. By the binomial expansion in Appendix~\ref{app:boundary}, $M_l(\nu_h)-M_l(\nu_0)=lz_*^{\,l-1}h\sum_jb_ju_j+O(h^2)$, and the $h^2$ term involves $\sum_jb_ju_j^2>0$. If $\sum_jb_ju_j\ne0$, the discrepancy is of order $h$ and the boundary is $h\asymp n^{-1/2}$; otherwise it is of order $h^2$ and the boundary is $h\asymp n^{-1/4}$. Knowing the null therefore improves on $n^{-1/(4m-4)}$ for every $m\ge3$, but not for $m=2$ with $\sum_jb_ju_j=0$. For instance, $\nu_h=\tfrac12(\delta_{z_*-h}+\delta_{z_*+h})$ and $\nu_0=\delta_{z_*}$ have moments $(1,z_*,z_*^2+h^2)$ and $(1,z_*,z_*^2)$, so only the last cutpoint probability changes, by $-e^{-z_*^2}h^2+O(h^4)$, and $\chi^2(P_{\nu_h}\|P_{\nu_0})\asymp h^4$; the boundary remains $n^{-1/4}$.
\end{remark}

\begin{remark}\label{rem:computation}
Because the thresholds are nested, $\max_l|\hp_l-p_l|$ is at most the Kolmogorov distance between the empirical and true distribution functions of the ungrouped maxima. The Dvoretzky--Kiefer--Wolfowitz inequality with Massart's constant \citep{massart1990} therefore allows $\varepsilon_n=\{\log(2/\alpha)/(2n)\}^{1/2}$, free of $m$, in \eqref{eq:boxtest}. For $m=2$ the test is a linear feasibility problem: a one-shape law $\nu'=b\delta_z$ lies in the box if and only if $\beta=\log b$ and $\zeta=\log z<0$ satisfy $\log\underline{M}_l\le\beta+l\zeta\le\log\overline{M}_l$ for $l=0,1,2$, where $\underline{M}_l=-\log\min(1,\hp_l+\varepsilon_n)$ and $\overline{M}_l=-\log\max(0,\hp_l-\varepsilon_n)$, with the conventions $\log0=-\infty$ and $\log\infty=\infty$. The constraint $\zeta<0$ is strict, and $\beta$ is unrestricted because $b=e^\beta>0$; a numerical implementation should respect both. For general $m$, $H_0$ may be enlarged to the set of vectors $p$ with $0<p_0<p_1<\dots<p_{2m-2}<1$, for which every $\log p_l$ exists, whose Hankel matrix $(-\log p_{i+j})_{0\le i,j<m}$ has a nonpositive smallest eigenvalue. Every law in $H_0$ belongs to this set. The resulting test is more conservative but still has size at most $\alpha$, and the proof of Theorem~\ref{thm:boundary}(ii) applies unchanged, since it uses only that null candidates have a nonpositive smallest eigenvalue.
\end{remark}

\subsection{The lower bound holds for every finite instrument}

Theorem~\ref{thm:boundary} concerns the geometric grid. The lower bound, however, does not depend on that structure.

\begin{proposition}\label{prop:anygrid}
Let $0<t_1<\dots<t_L$ be any fixed thresholds, $L\ge1$, and let $P^n_{\nu,t}$ be the law of $n$ independent maxima grouped at these thresholds. With $\nu_h$ as in \eqref{eq:cluster} and $\tilde\nu_h$ as in Theorem~\ref{thm:boundary}(i), $nh^{4m-4}\to0$ implies $\|P^n_{\nu_h,t}-P^n_{\tilde\nu_h,t}\|_{\TV}\to0$.
\end{proposition}

The proof, in Appendix~\ref{app:anygrid}, replaces the integer moments in \eqref{eq:moments} by the smooth functions $z\mapsto z^{\kappa}$ with $\kappa=d^{-1}\log(t/x_0)$ and uses a Taylor expansion of order $2m-3$. The same null laws $\tilde\nu_h$ serve every fixed instrument. Hence no other fixed finite set of cutpoints can improve the separation-rate exponent attained by the $2m-1$ geometric cutpoints of Theorem~\ref{thm:boundary}. The argument does not control grids that change with $n$, adaptively chosen cutpoints or exact observations: the constants in the proof grow with $|\log t|$, so it does not extend directly to ungrouped maxima, and attributing the rate to grouping itself would require a comparison with the ungrouped experiment. The exponent $4m-4$ may be compared with the local minimax exponent $4m-2$ that \citet{heinrich2018} obtain for estimating a mixing distribution with $m$ atoms near a single atom, under their assumptions and for an estimation risk rather than the power of a test. Heuristically, estimation requires control of one further moment, mirroring the gap between parts~(i) and~(ii) of Proposition~\ref{prop:ident}.

Figure~\ref{fig:main}(a) illustrates the order of the bound. For one cluster with $m=2$ and one with $m=3$, it shows the population $\chi^2$ divergence between the grouped laws under $\nu_h$ and $\tilde\nu_h$; it does not measure the power of a particular test. On a logarithmic scale the fitted slopes are $3{\cdot}98$ and $7{\cdot}87$, close to $4m-4=4$ and $8$.

\section{A studentized test for two shapes}\label{sec:student}

For $m=2$, the three cutpoints $x_0,x_1,x_2$ support a simple asymptotic test. Let
\[
T=\det H_2=M_0M_2-M_1^2=\tfrac12\sum_{j,k}b_jb_k(z_j-z_k)^2 .
\]
Hence $T\ge0$, with equality exactly for one-shape laws; for two shapes $T=b_1b_2(z_1-z_2)^2$. The statistic thus detects heterogeneity of the nodes, although three cutpoints do not identify the individual nodes and masses (Proposition~\ref{prop:ident}(iv)). Let $p_l=F(x_l)$, let $\hat T$ be the plug-in estimator obtained from $\hat M_l=-\log\hp_l$, and set
\[
g=\Bigl(-\frac{M_2}{p_0},\;\frac{2M_1}{p_1},\;-\frac{M_0}{p_2}\Bigr)^{\!\top},\qquad
\Sigma_{il}=p_{\min(i,l)}-p_ip_l\quad(0\le i,l\le2),
\]
which are the gradient of $T$ in $(p_0,p_1,p_2)$ and the asymptotic covariance matrix of $n^{1/2}(\hp_0,\hp_1,\hp_2)$. When all four cells have positive probability, $\Sigma$ is positive definite, because no nontrivial linear combination of the nested indicators is almost surely constant. Since $g\ne0$, it follows that $v=g^\top\Sigma g>0$. Let $\hat v$ be obtained by substituting $\hp$ for $p$, and reject when
\begin{equation}\label{eq:student}
Z_n=n^{1/2}\hat T/\hat v^{1/2}>\Phi^{-1}(1-\alpha).
\end{equation}
Samples with an empty cell are not rejected; their probability tends to zero exponentially fast under every law considered below. The test is one-sided because $T\ge0$.

\begin{proposition}\label{prop:student}
Consider the test \eqref{eq:student}.
\begin{itemize}
\item[(i)] Under any fixed one-shape law, the rejection probability of \eqref{eq:student} tends to $\alpha$. Under any fixed law with at least two shapes, it tends to one.
\item[(ii)] Let $\nu_n$ be two-shape laws whose cutpoint probabilities $p^{(n)}$ converge to those, $p^0$, of a one-shape law at which the variance is $v_0$, and suppose $n^{1/2}T(\nu_n)\to\delta\ge0$. Then the rejection probability tends to $\Phi\{\delta v_0^{-1/2}-\Phi^{-1}(1-\alpha)\}$.
\end{itemize}
\end{proposition}

The proof is in Appendix~\ref{app:student}; the covariance $\Sigma$ accounts for the dependence between the three nested empirical fractions. As an example, take $x_0=1$ and two shapes $s-h$ and $s+h$ with equal coefficients $K/2$, and write $z=e^{-ds}$. Then $M_l=Kz^l\cosh(ldh)$ and $T=K^2z^2\sinh^2(dh)$. If $n^{1/4}h\to\tau$, then $n^{1/2}T\to K^2z^2d^2\tau^2$, and the limiting power is
\begin{equation}\label{eq:localpower}
\Phi\bigl\{K^2z^2d^2\tau^2v_0^{-1/2}-\Phi^{-1}(1-\alpha)\bigr\},
\end{equation}
which exceeds $\alpha$ for every $\tau>0$. The test therefore has nontrivial power exactly on the boundary scale $nh^{4}\asymp1$ of Theorem~\ref{thm:boundary}, which shows that the boundary is sharp for $m=2$ up to constants. Compared with the box test \eqref{eq:boxtest}, whose size is at most $\alpha$ for every $n$, the studentized test has an explicit local power function but uses an asymptotic critical value, so its level is attained only asymptotically and pointwise at fixed one-shape laws. We do not claim that its power exceeds that of the box test.

\section{Simulation}\label{sec:sim}

We examined the finite-sample behaviour of \eqref{eq:student} in the example above with $K=s=1$, $d=0{\cdot}7$, $x_0=1$ and $\alpha=0{\cdot}05$, setting $h=\tau n^{-1/4}$. Each sample was drawn directly from the multinomial distribution on the four observable bins. Table~\ref{tab:sim} reports rejection proportions from $10^5$ independent samples per cell, with Monte Carlo standard errors of at most $0{\cdot}0016$. The last row gives the limit \eqref{eq:localpower}, with $v_0=0{\cdot}2859$.

\begin{table}[htb]
\centering
\caption{Rejection proportions of the studentized test \eqref{eq:student} at nominal level $0{\cdot}05$, from $10^5$ multinomial samples per cell; Monte Carlo standard errors are at most $0{\cdot}0016$. The last row is the limiting power \eqref{eq:localpower}.}\label{tab:sim}
\begin{tabular}{lccc}
\toprule
$n$ & $\tau=0$ & $\tau=1{\cdot}5$ & $\tau=2{\cdot}5$\\
\midrule
2000 & $0{\cdot}0526$ & $0{\cdot}1330$ & $0{\cdot}4116$\\
8000 & $0{\cdot}0510$ & $0{\cdot}1307$ & $0{\cdot}4090$\\
32000 & $0{\cdot}0508$ & $0{\cdot}1299$ & $0{\cdot}4075$\\
\midrule
Limit & $0{\cdot}0500$ & $0{\cdot}1279$ & $0{\cdot}4081$\\
\bottomrule
\end{tabular}
\end{table}

\begin{figure}[htb]
\centering
\includegraphics[width=\textwidth]{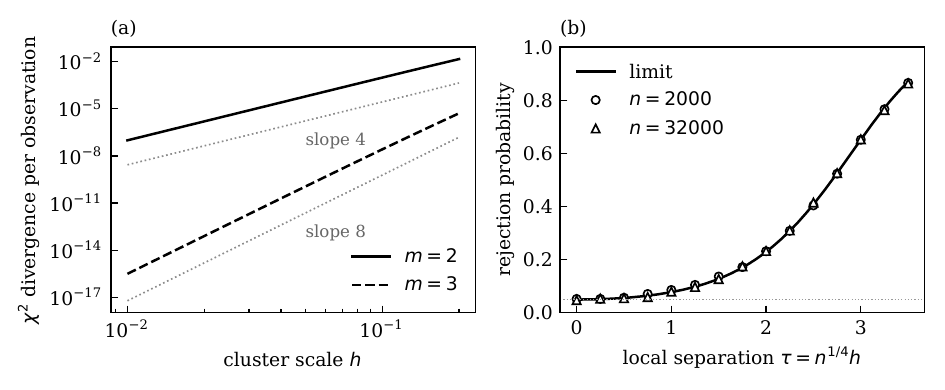}
\caption{(a) One-observation $\chi^2$ divergence between the grouped laws under $\nu_h$ and under the quadrature null $\tilde\nu_h$, with $2m-1$ geometric cutpoints and $z_*=0{\cdot}5$. Solid line: $m=2$, $u=(-1,1)$, $b=(1,1)$. Dashed line: $m=3$, $u=(-1,0{\cdot}2,1)$, $b=(0{\cdot}5,1,0{\cdot}7)$. Dotted lines: reference slopes $4$ and $8$. (b) Rejection probability of the studentized test against $\tau=n^{1/4}h$ in the design of Table~\ref{tab:sim}. Solid line: limit \eqref{eq:localpower}. Circles and triangles: $n=2000$ and $n=32000$, $10^4$ samples per point. Dotted line: nominal level.}\label{fig:main}
\end{figure}

At $n=2000$ the empirical size, $0{\cdot}0526$, exceeds the nominal level by about $3{\cdot}8$ Monte Carlo standard errors. It moves towards $0{\cdot}05$ as $n$ grows and is $0{\cdot}0508$ at $n=32000$. At both separations the empirical power is within $0{\cdot}006$ of the limit. It stays essentially constant as the sample size increases sixteenfold, as it should, because the alternatives approach the null at the boundary rate. Figure~\ref{fig:main}(b) shows the whole local power curve, which agrees with \eqref{eq:localpower} already at $n=2000$. These simulations concern one design, $(K,s,d,\alpha)$, and the studentized test only; they do not assess the box test \eqref{eq:boxtest}, unequal masses or cells of small probability. NumPy~2.5.0 corrected the binomial sampler used by \texttt{Generator.multinomial}, so earlier versions draw different samples from the same seed and give entries that differ at the level of Monte Carlo error.

\section{Discussion}\label{sec:disc}

A fixed grid of cutpoints determines which distinctions between shape measures can ever be learned. A grouped instrument with three geometric cutpoints can detect a second shape without being able to assign the two shapes and their coefficients, whereas four cutpoints resolve both under a two-shape bound. In finite samples, distinguishability then depends on the relation between sample size and shape spacing, even when each shape carries a fixed positive coefficient. Theorem~\ref{thm:boundary} and Proposition~\ref{prop:anygrid} thus provide an operational counterpart, for grouped data, to the population equivalence classes of the product model.

Several questions remain open. The results assume independent and identically distributed maxima and a fixed grid, and they treat a single cluster. Laws combining a merging cluster with well-separated shapes would require more cutpoints and a localized version of the Hankel argument. A matching lower bound for exact, ungrouped maxima is not established here, nor is a power comparison between the box test and the studentized test, or a simulation of the box test for $m=3$. Finally, the grid affects the power constant through both $z=e^{-ds}$ and the multinomial variance in \eqref{eq:localpower}. A design that only maximizes a moment discrepancy can place cutpoints where the empirical log-probabilities are unstable, so a grid that is robust over a range of plausible scales and shapes calls for a separate optimization.

\section*{Supplementary material}

The ancillary script \texttt{grouped\_maxima\_simulation.py}, with its random seed, implements the simulations for Table~\ref{tab:sim} and Fig.~\ref{fig:main} and computes $v_0$, using \texttt{numpy}, \texttt{scipy} and, for the figure, \texttt{matplotlib}. Its reference outputs, produced with Python~3.13, NumPy~2.5.3, SciPy~1.18.1 and Matplotlib~3.11.2, are provided with it, including the simulated points of Fig.~\ref{fig:main}(b).

\appendix
\section{Proofs}\label{app:proofs}

Throughout, $C$ denotes a constant that may depend on $m$, $z_*$, $(b_j)$ and $(u_j)$ but not on $h$ or $n$, and whose value may change from line to line. Let $\nu_0=B\delta_{z_*}$ with $B=\sum_jb_j$ be the limit of $\nu_h$. Its cutpoint probabilities $p_l^0=\exp(-Bz_*^l)$ lie in $(0,1)$ and increase strictly in $l$, so every cell of the limiting grouped law has positive probability.

\subsection{Proof of Theorem~\ref{thm:boundary}}\label{app:boundary}

\textit{Part} (i). Apply Lemma~\ref{lem:quad} to $\rho=\sum_jb_j\delta_{u_j}$, obtaining $\tilde\rho=\sum_{k=1}^{m-1}w_k\delta_{v_k}$, and let $\tilde\nu_h=\sum_kw_k\delta_{z_*+hv_k}$. Since the $v_k$ lie between the extreme offsets, $\tilde\nu_h\in H_0$ for small $h$. By the binomial theorem,
\[
M_l(\nu_h)-M_l(\tilde\nu_h)=\sum_{i=0}^l\binom{l}{i}z_*^{\,l-i}h^i\int t^i\,(\rho-\tilde\rho)(dt).
\]
The terms with $i\le2m-3$ vanish, so $M_l(\nu_h)=M_l(\tilde\nu_h)$ for $l\le2m-3$ and $|M_{2m-2}(\nu_h)-M_{2m-2}(\tilde\nu_h)|=h^{2m-2}\int Q^2d\rho$. Because $|e^{-x}-e^{-y}|\le|x-y|$ for $x,y\ge0$, the cutpoint probabilities, and hence the cell probabilities $\pi_l$, of the two grouped laws differ by at most $Ch^{2m-2}$. The cell probabilities of $P_{\tilde\nu_h}$ converge to those of $P_{\nu_0}$, which are positive, so
\[
\chi^2(P_{\nu_h}\,\|\,P_{\tilde\nu_h})=\sum_l\frac{\{\pi_l(\nu_h)-\pi_l(\tilde\nu_h)\}^2}{\pi_l(\tilde\nu_h)}\le Ch^{4m-4}.
\]
Relative entropy is additive over independent observations and bounded by the $\chi^2$ divergence \citep[\S2.4]{tsybakov2009}. Hence $\mathrm{KL}(P^n_{\nu_h}\|P^n_{\tilde\nu_h})\le Cnh^{4m-4}\to0$, and Pinsker's inequality gives $\|P^n_{\nu_h}-P^n_{\tilde\nu_h}\|_{\TV}\to0$. For any test with size at most $\alpha$ over $H_0$, $E_{\nu_h}\phi\le E_{\tilde\nu_h}\phi+\|P^n_{\nu_h}-P^n_{\tilde\nu_h}\|_{\TV}\le\alpha+o(1)$.

\textit{Part} (ii), \textit{size}. Let $\nu\in H_0$. Each $\hp_l$ is a mean of $n$ independent Bernoulli$\{p_l(\nu)\}$ variables. By Hoeffding's inequality \citep{hoeffding1963}, $\pr\{|\hp_l-p_l(\nu)|>\varepsilon_n\}\le2\exp(-2n\varepsilon_n^2)=\alpha/(2m-1)$, and the union bound over the $2m-1$ cutpoints gives $\pr\{\max_l|\hp_l-p_l(\nu)|>\varepsilon_n\}\le\alpha$. On the complementary event, $\nu$ itself lies in the box, so $\phi_n=0$.

\textit{Part} (ii), \textit{power}. Let $\eta=\min_lp_l^0/2$ and $U=\{p\in\R^{2m-1}:\min_lp_l\ge\eta\}$. On $U$ the map $\Psi(p)=(-\log p_{i+j})_{0\le i,j<m}$ satisfies $\|\Psi(p)-\Psi(q)\|_2\le\|\Psi(p)-\Psi(q)\|_F\le(m/\eta)\max_l|p_l-q_l|$. Let $V=(z_j^i)_{0\le i,j<m}$ with $z_j=z_*+hu_j$. The binomial theorem gives $V=\Gamma D_hW$, where $\Gamma_{ik}=\binom{i}{k}z_*^{\,i-k}$ is unit lower triangular, $D_h=\diag(1,h,\dots,h^{m-1})$ and $W_{kj}=u_j^k$ is an invertible Vandermonde matrix. For $h\le1$, the smallest singular value of $V$ is therefore at least $\sigma_{\min}(\Gamma)\sigma_{\min}(W)h^{m-1}$. Since $H_m(\nu_h)=V\diag(b)V^\top$, it follows that $\lambda_{\min}\{H_m(\nu_h)\}\ge c_0h^{2m-2}$ with $c_0=\min_jb_j\,\sigma_{\min}(\Gamma)^2\sigma_{\min}(W)^2>0$. (Under Remark~\ref{rem:geometry}, $W=W(h)$ converges to an invertible matrix and the same bound holds for small $h$.) The order is exact: by part~(i), $H_m(\nu_h)-H_m(\tilde\nu_h)$ has a single nonzero entry, in position $(m-1,m-1)$, equal to $h^{2m-2}\int Q^2d\rho$, and $\lambda_{\min}\{H_m(\tilde\nu_h)\}=0$, so Weyl's inequality gives $\lambda_{\min}\{H_m(\nu_h)\}\le h^{2m-2}\int Q^2d\rho$. Every $\nu'\in H_0$ has $\rank H_m(\nu')\le m-1$ and $H_m(\nu')\succeq0$, so $\lambda_{\min}\{H_m(\nu')\}=0$. If $p(\nu')\in U$, Weyl's inequality gives
\[
c_0h^{2m-2}\le\|\Psi\{p(\nu_h)\}-\Psi\{p(\nu')\}\|_2\le(m/\eta)\max_l|p_l(\nu_h)-p_l(\nu')|.
\]
If $p(\nu')\notin U$, then $\max_l|p_l(\nu_h)-p_l(\nu')|\ge\eta/2$ for small $h$, because $p(\nu_h)\to p^0$. Hence $\max_l|p_l(\nu_h)-p_l(\nu')|\ge\delta_h=\min(c_0\eta h^{2m-2}/m,\eta/2)$ for all $\nu'\in H_0$. If $\max_l|\hp_l-p_l(\nu_h)|<\delta_h-\varepsilon_n$, no null law lies within $\varepsilon_n$ of $\hp$, and $\phi_n=1$. Now $\max_l|\hp_l-p_l(\nu_h)|=O_p(n^{-1/2})$ and $n^{1/2}\varepsilon_n$ is constant, while $n^{1/2}\delta_h\to\infty$ because $nh^{4m-4}\to\infty$. Therefore $E_{\nu_h}\phi_n\to1$. \qed

\subsection{Proof of Proposition~\ref{prop:anygrid}}\label{app:anygrid}

For a threshold $t>0$ put $\kappa=d^{-1}\log(t/x_0)$. Since $a_jt^{-s_j}=b_j(t/x_0)^{-s_j}=b_jz_j^{\kappa}$, we have $-\log F(t)=\int f_\kappa\,d\nu$ with $f_\kappa(z)=z^{\kappa}$, which is infinitely differentiable on $(0,\infty)$. Let $R=\max_j|u_j|$ and expand $f_\kappa(z_*+hy)$ to order $2m-3$ about $z_*$, for $|y|\le R$. The polynomial part integrates to the same value under $\rho$ and $\tilde\rho$ by Lemma~\ref{lem:quad}, and both measures have total mass $B$. The Lagrange remainder is therefore bounded by
\[
\bigl|-\log F_{\nu_h}(t)+\log F_{\tilde\nu_h}(t)\bigr|\le\frac{2B(Rh)^{2m-2}}{(2m-2)!}\sup_{|w-z_*|\le Rh}|f_\kappa^{(2m-2)}(w)|\le C_th^{2m-2},
\]
where $C_t$ depends on $t$. With finitely many thresholds the cell probabilities therefore differ by $O(h^{2m-2})$. The limiting law $F_{\nu_0}(t)=\exp\{-B(t/x_0)^{-s_*}\}$, with $s_*=-d^{-1}\log z_*$, is continuous and strictly increasing from $0$ to $1$, so all its cells at distinct thresholds have positive probability. The rest of the argument is that of Theorem~\ref{thm:boundary}(i). \qed

\subsection{Proof of Proposition~\ref{prop:student}}\label{app:student}

Fix a one-shape law with cutpoint probabilities $p^0$ and variance $v_0>0$. The map $p\mapsto T(p)=\log p_0\log p_2-(\log p_1)^2$ is continuously differentiable near $p^0$, with gradient $g$. Let $\nu_n$ be laws with cutpoint probabilities $p^{(n)}\to p^0$. The vectors $\{1(Y_i\le x_l)\}_{l=0,1,2}$ are bounded, and their covariance matrices converge to $\Sigma_0$, so the Lindeberg--Feller theorem gives $n^{1/2}(\hp-p^{(n)})\to N(0,\Sigma_0)$ in distribution. By the mean value theorem, $n^{1/2}\{\hat T-T(p^{(n)})\}=\nabla T(\bar p)^\top n^{1/2}(\hp-p^{(n)})$ for some $\bar p$ between $\hp$ and $p^{(n)}$. Since $\bar p\to p^0$ in probability, this converges in distribution to $N(0,v_0)$ \citep[Ch.~3]{vandervaart1998}. Also $\hat v\to v_0$ in probability, and the probability of an empty cell tends to zero. If $n^{1/2}T(p^{(n)})\to\delta$, then $Z_n\to N(\delta v_0^{-1/2},1)$ in distribution, which proves~(ii). Part~(i) at a one-shape law is the case $p^{(n)}=p^0$ and $\delta=0$. Under a fixed law with at least two shapes, $T>0$, $\hat T\to T$ and $\hat v=O_p(1)$, so $Z_n\to\infty$ in probability. \qed

\end{document}